\documentclass{article}
\usepackage{iclr2027_conference,times}
\usepackage{amsmath,amsfonts,bm}

\def\eqref#1{equation~\ref{#1}}

\def\1{\bm{1}}

\DeclareMathAlphabet{\mathsfit}{\encodingdefault}{\sfdefault}{m}{sl}
\SetMathAlphabet{\mathsfit}{bold}{\encodingdefault}{\sfdefault}{bx}{n}

\usepackage{relsize}
\usepackage{hyperref}
\usepackage{url}
\usepackage{booktabs}
\usepackage{graphicx}
\usepackage{subcaption}
\usepackage{siunitx}
\usepackage{algorithm}
\usepackage{algpseudocode}
\usepackage{amsmath,amssymb}
\usepackage{pgfplots}
\usepackage{placeins}
\usepackage{calc}

\usepackage{multirow}
\pgfplotsset{compat=1.18}
\usepackage{amsthm}
\newtheorem{proposition}{Proposition}
\newcommand{\pred}{\mathrm{pred}}
\newcommand{\succc}{\mathrm{succ}}
\newcommand{\pmstd}[1]{\,{\scriptsize\textpm\,#1}}

\algrenewcommand\algorithmicrequire{\textbf{Input:}}
\algrenewcommand\algorithmicensure{\textbf{Output:}}
\algrenewcommand\algorithmiccomment[1]{\hfill\(\triangleright\)~\textit{#1}}

\makeatletter
\newcommand{\Stage}[1]{\Statex\hskip\ALG@thistlm\textbf{#1}}
\makeatother

\usepackage{tikz}
\usetikzlibrary{arrows.meta, positioning, calc, backgrounds, fit}
\definecolor{taskc}{RGB}{0,128,128}
\definecolor{machc}{RGB}{123,63,180}
\definecolor{attnc}{RGB}{30,90,200}
\definecolor{envc}{RGB}{214,120,20}
\definecolor{redc}{RGB}{190,30,30}
\definecolor{rewc}{RGB}{40,140,60}
\title{SCHEMA: Hierarchical Reinforcement Learning for Scheduling Under Communication Contention}

\author{Asiye Baghbani \\
  Huawei Technologies Canada \\
  \texttt{asiye.baghbani1@huawei.com}
  \And
  Mohamed Chaaben\\
  Huawei Technologies Canada \\
  \texttt{mohamed.chaaben@h-partners.com}
  \AND
  Bradley Venables \\
  Huawei Technologies Canada \\
  \texttt{bradley.venables1@huawei.com}
  \And
  Louis-Philippe Hamelin \\
  Huawei Technologies Canada \\
  \texttt{louis.hamelin@huawei.com}
}

\iclrfinalcopy
\begin{document}

\maketitle

\begin{abstract}
Scheduling a large graph of dependent tasks on a small pool of machines is a foundational problem in distributed and high-performance computing, with applications in cloud job scheduling, compiler operator placement, and computation-graph execution on accelerators, among others. It is hardest when tasks vastly outnumber machines, where communication, not computation, dominates makespan. Most schedulers treat the cost of moving data between machines as fixed and known in advance. Under contention this fails. When data transfers compete for shared resources, the cost of communication is no longer fixed but depends on the scheduler's own earlier placements. A value function trained under static costs therefore mispredicts the makespan actually achieved, and the error grows as contention increases. SCHEMA is a reinforcement-learning framework built around this effect. It casts scheduling as a hierarchical Markov decision process whose two levels, selecting a task, then its machine, are pointer networks that attend over the current frontier, keeping inference tractable on graphs with more than sixteen thousand tasks. Rather than a fixed cost table, communication is modeled as an environment of capacity-limited communication tiers whose occupancy grows as tasks are placed; SCHEMA predicts the tier each data transfer would use under current load and exposes this to the policy alongside structural graph features. Trained with PPO and evaluated on four workloads from 90 to 16{,}208 tasks against nine classical and learned baselines, SCHEMA matches the strongest schedulers on small graphs, and its margin over the strongest baseline grows with graph size, reaching 18\% on the largest workload. Ablation studies attribute independent gains to the congestion-aware environment, the tier-estimation features, and the hierarchical policy, and removing any one lengthens the largest schedule by more than 50\%.
\end{abstract}

\section{Introduction}

Scheduling a directed acyclic graph (DAG) of dependent tasks onto a set of machines is a classical problem in computing \citep{kwok1999static, heft}, underlying applications that range from executing computation graphs on clusters of accelerators \citep{Mirhoseini2017Device, placeto}, to placing operations in a compiler \citep{Dajiang2024E2EMap}, to dispatching jobs in the cloud \citep{decima}. Its difficulty depends on the number of machines available relative to the amount of work. When machines are plentiful, tasks can be spread across them and dependencies rarely compete for the same resources. The setting that matters in practice is the opposite one, in which tens of thousands of dependent tasks must run on a few dozen machines. This setting is hard for several reasons at once. The scheduler must order a large number of dependency-constrained decisions toward a single makespan objective; tasks with widely varying execution times must be packed onto machines that are rarely idle; and because those machines are joined by an interconnect of limited capacity, the movement of data between them, rather than the computation itself, becomes the dominant factor in performance.

A scheduler's effectiveness rests on how accurately it accounts for the cost of moving data between machines. Nearly all existing methods make the same assumption, that the cost of a transfer is fixed and known in advance, determined by the volume of data and the bandwidth and latency of the link that carries it. Classical list-scheduling heuristics such as HEFT and CPOP \citep{heft} were built on this assumption, and the learning-based schedulers that improved on them inherited it, encoding communication as a static cost on each edge of the graph. The assumption holds only when machines are abundant and transfers rarely coincide. When many tasks compete for few machines, it fails. Transfers collide on the same links, and the cost of moving data no longer depends on the data alone — it depends on what else is moving at the same time.

This dependence makes communication cost \emph{endogenous}, determined not by the workload alone but by the scheduler's own prior placements. A scheduler that assumes static costs therefore optimizes against an inaccurate model of the system it is producing, and underestimates the makespan its schedule will achieve. For learned schedulers the effect is more than a modeling error. A reinforcement-learning scheduler relies on a value function that estimates the makespan-to-go from each state. When this value function is learned under a static cost model, its estimates are systematically lower than the makespan actually realized, and the gap grows as contention increases. The policy is therefore trained toward a target that is least accurate exactly when machines are scarce and communication is heavy. {Training under contention is not enough on its own: a policy that cannot observe contention sees the realized cost but not its cause, and cannot tell which of its placements created the congestion.}

This work introduces SCHEMA, a scheduler that makes communication contention an explicit, dynamic part of the learning problem. SCHEMA models the interconnect as a set of {capacity-limited communication tiers. Data occupies a tier until its consumer reads it and moves to a higher-cost tier when its preferred tier is full,} so that the cost the scheduler observes reflects the traffic its own decisions have created. {For each candidate placement, SCHEMA estimates the tier each transfer would take under the current load and exposes these estimates to the policy, so contention is not only part of the environment but visible in what the policy observes.} Scheduling is cast as a hierarchical policy that first selects which ready task to place and then selects its machine, each level parameterized as a Transformer over the current set of ready tasks and available machines. The policy is trained end-to-end with PPO under a dense, potential-based reward for which maximizing return is equivalent to minimizing the terminal makespan.

This study makes the following contributions:

\begin{itemize}
    \item It identifies that, when machines are scarce, communication cost is endogenous, determined by the scheduler's own prior placements, and shows that scheduling under a static cost model yields makespan estimates that are systematically biased, with the bias growing as contention increases.
    \item It introduces SCHEMA, a hierarchical reinforcement learning scheduler that makes communication contention a live part of the environment through a capacity-limited tier model, and observable to the policy through tier-estimation features, so a two-level transformer-based policy selects a task and then its machine against the congestion it sees.
    \item It demonstrates that SCHEMA scales to DAGs of {more than sixteen thousand} tasks on a limited pool of machines, the setting in which communication contention is the binding constraint.
    \item It shows across four workloads that SCHEMA's advantage over classical and learned schedulers grows with {graph size and communication load} and is largest on the biggest, most contended graph, that its lead over a contention-aware heuristic holds as the platform's tier capacity and machine count change, and attributes this advantage through ablations on two graphs to the congestion-aware environment, the tier-estimation features, and the hierarchical policy.
\end{itemize}

\section{Related Work}
Work on heterogeneous DAG scheduling has followed two directions, improving how scheduling decisions are made and improving how computation and communication costs are modeled. SCHEMA brings these together, learning the scheduling decisions while making communication contention part of the environment the policy sees.

Most classical schedulers are heuristics that build a schedule one decision at a time. The largest class is list scheduling, where tasks are given priorities and then mapped to machines by a fixed rule. HEFT and CPOP~\citep{heft} are the standard examples. HEFT orders tasks by upward rank, an estimate of the remaining critical path, and places each on the machine that gives it the earliest finish, while CPOP schedules along a critical path found from upward and downward ranks. Related methods such as DLS, HCPT, and SDBATS~\citep{dls,hcpt,sdbats} differ mainly in how they set priorities. Later heuristics such as PEFT~\citep{peft} and IPEFT~\citep{ipeft} add stronger look-ahead, but the principle is unchanged. Decisions follow hand-crafted priorities and rules fixed in advance, limiting their ability to adapt beyond the assumptions built into them.

Because each placement is committed once made, a good local choice can still lead to a poor overall schedule~\citep{heft,mpqga}. Global-search methods address this by exploring many candidate schedules; genetic algorithms, particle-swarm, and ant-colony optimization have all been applied to heterogeneous scheduling~\citep{mpqga,pso,aco}, recovering from poor local choices at the cost of evaluating many candidates. A separate line handles uncertainty in task durations, communication times, or resource availability~\citep{canon2010robust,lombardi2013robust}. For the problem studied here, however, communication cost is not merely an exogenous quantity. It is shaped by earlier decisions, since previous placements determine which transfers later compete for the same resources. These approaches still rely primarily on hand-designed search procedures or scheduling rules.

Learning-based schedulers replace or augment hand-crafted rules with policies learned by interacting with the scheduling environment. Decima~\citep{decima}, DeepSoCS~\citep{deepsocs}, and READYS~\citep{readys} pair reinforcement learning with a graph representation of the DAG. What such a policy can learn, however, is limited by the environment it trains in. An effect the environment leaves out cannot be captured by the policy, and contention is one such effect. For instance, READYS assumes communication overlaps with computation and ignores its cost~\citep{readys}. SCALE~\citep{scale} learns machine selection with a pointer network while a fixed rule picks the next task, on workflows of a few tasks with a static per-edge communication cost. Doppler~\citep{doppler} learns both decisions with a two-level vertex-then-device policy; this task-then-machine decomposition, which SCHEMA also adopts, appears as early as \citet{lera2024multi}. Doppler's simulator charges a fixed cost per transfer, and although its final stage trains on measured execution times, the policy's inputs carry no measure of link load. Device-placement methods such as Placeto~\citep{placeto} and GDP~\citep{gdp} learn to place the operations of a computation graph onto devices, with communication folded into the runtime measured or simulated for each placement. In none of these methods is contention represented in what the policy observes, so the policy cannot anticipate the congestion its own placements create.

Recent work has also applied large language models (LLMs) to heterogeneous workflow scheduling. GLS~\citep{gls} uses an LLM for network-aware task placement, and LLMCS~\citep{llmcs} for DAG-aware cloud workflow scheduling. GLS fixes task selection to first-come, first-served, while LLMCS combines an LLM with heuristics and optimization. Neither, though, learns task and machine selection jointly, and both treat communication as a fixed input.

Communication has long been central to DAG scheduling. HEFT and similar methods model it through edge costs that depend on the data volume and the two processors~\citep{heft}, but assume contention-free links, where one transfer does not affect another. Contention-aware scheduling drops this assumption by modeling communication resources explicitly. Early work mapped communication edges onto network links, so that link availability limits when a transfer can happen~\citep{sinnen2004list, sinnen2005communication}, and later work extended this to heterogeneous interconnects~\citep{xie2015heterogeneity} and shared buses, where computation and communication are scheduled together and messages compete for limited resources. There, a transfer's delay depends on the rest of the schedule, not on its edge alone. These methods make contention part of the model, but still schedule with hand-designed list heuristics~\citep{roy2022contention}, metaheuristic search~\citep{gatmc2026}, or exact formulations that are tractable only for small instances~\citep{roy2020contention}. A few recent works bring learning into this setting. RL-TMC~\citep{rahim2026reinforcement} learns task priorities for contention-aware co-scheduling on a shared bus, then passes them to a list-scheduling heuristic that assigns processors and schedules messages under bus-contention constraints. Learning is thus confined to the task order, and contention reaches the policy only through the final makespan, not through what it observes. At the cluster level, \citet{ryu2023network} learn job scheduling under network contention, but for independent jobs rather than a dependency graph.

SCHEMA unifies these two lines of work. It learns both task selection and machine assignment inside an environment where communication cost evolves with the contention its own placements create. This is what sets it apart. Prior learned schedulers, including those that share its two-level task-then-machine structure, optimize against a static communication model and never see the contention they generate; contention-aware schedulers model that contention but learn, at most, the task order, assigning machines by fixed heuristics. To our knowledge, SCHEMA is the first learned DAG scheduler in which both task selection and machine assignment are learned directly against live, self-induced contention, the setting in which communication, not computation, determines the makespan.

\section{Method}
\label{sec:method}

\subsection{Problem Setup}
\label{sec:setup-method}

A workload is a directed acyclic graph $G=(V,E)$ with $N=|V|$ tasks. Each edge $(u,v)\in E$ is a dependency, meaning task $v$ cannot start until task $u$ has finished and the data it produces, of size $d_{uv}$, has reached $v$'s machine. The tasks run on a set of $M$ machines, with $N \gg M$. A task $v$ takes time $w_{v,m}$ on machine $m$, and each machine executes one task at a time.

\begin{figure}[ht]
\centering
\includegraphics[width=0.9\textwidth]{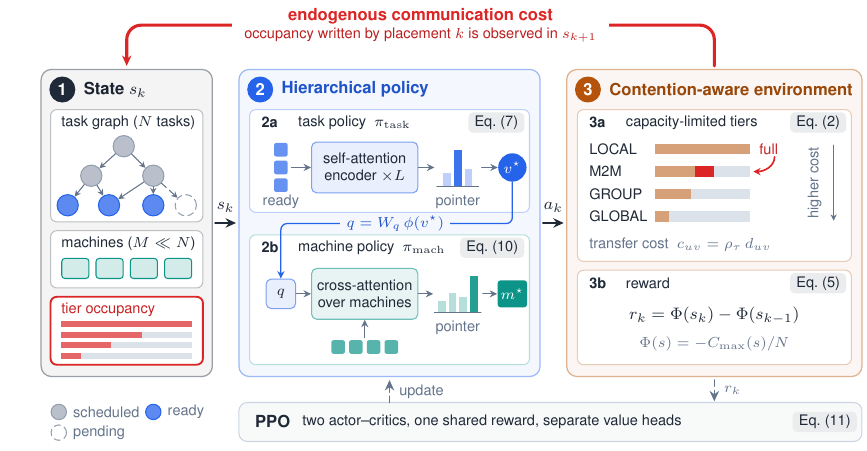}
\caption{One decision step of \textsc{SCHEMA}. From state $s_k$ \textbf{(1)}, the policy selects a task and then a machine \textbf{(2)}; the environment places them on capacity-limited tiers and returns the reward \textbf{(3)}. The occupancy written re-enters the next state (red), making communication cost endogenous.}
\label{fig:framework}
\end{figure}

Machines are joined by an interconnect with several tiers, ordered from fastest and cheapest to slowest and most costly. The tiers open to a transfer depend on where its two machines sit relative to one another, for example on the same machine, joined by a direct link, in the same group, or in different groups without a link. Every tier except the last holds only a limited number of transfers at once. A transfer takes the cheapest open tier that still has availability, and moves up to the next when that one is full, paying a higher cost. It holds its place from the moment its data is produced until the data is read. This cost can be stated precisely. In the standard model, a transfer between machines $m$ and $m'$ has a fixed cost,
\begin{equation}
    c^{\mathrm{static}}_{uv}(m,m') = \rho_{0}(m,m')\, d_{uv},
    \label{eq:static-cost}
\end{equation}
where $\rho_{0}(m,m')$ is the per-unit cost of the cheapest tier available to the pair, and the cost does not depend on any other transfer. SCHEMA replaces this fixed cost with the tiers above. Each machine pair $(m,m')$ has an ordered ladder of tiers $\mathcal{T}(m,m')$, where tier $t$ has capacity $\kappa_t$ and per-unit cost $\rho_t$. When the transfer on edge $(u,v)$ begins, at the finish time $f_u$ of $u$, it takes the cheapest tier that still has spare capacity,
\begin{equation}
    \tau_{uv} = \min\bigl\{\, t \in \mathcal{T}(m,m') \;:\; o_t(f_u) < \kappa_t \,\bigr\},
    \label{eq:tier-select}
\end{equation}
where $o_t(f_u)$ counts the transfers already on tier $t$ at time $f_u$, and the transfer holds that tier over $[\,f_u,\, s_v\,)$, from when $u$ finishes to when $v$ starts at $s_v$. Its realized cost is
\begin{equation}
    c_{uv} = \rho_{\tau_{uv}}\, d_{uv},
    \label{eq:realized-cost}
\end{equation}
with $d_{uv}$ the size of that data. Because $o_t$ is set by every transfer scheduled before it, a transfer's cost depends on the placements already made, which makes its cost \emph{endogenous}. The fixed-cost model of~\eqref{eq:static-cost} is the special case $\kappa_t \to \infty$ of~\eqref{eq:tier-select}, where every transfer stays on the cheapest tier regardless of load. A schedule assigns each task to a machine and fixes the order in which each machine runs its tasks. Once it is fixed, the start and finish times of all tasks, and the availability of each machine, follow from the dependencies, the assignment and order, and the transfer costs above. The goal is to find the schedule that minimizes the makespan ($C_{\max}$), the time at which the last task finishes,
\begin{equation}
    \label{eq:makespan}
    C_{\max} = \max_{v \in V} f_v .
\end{equation}
Because $N \gg M$, machines are rarely idle, transfers often overlap, and communication becomes the main factor in makespan. Minimizing makespan when scheduling a task graph onto multiple machines is NP-hard even without communication, and the tier model only tightens the coupling between placements; the goal is therefore a high-quality schedule, not a provably optimal one.
Building the schedule one task at a time makes this a sequential decision problem. At each step, a task whose dependencies are all met is placed on a machine, its start and finish times are set, and the tasks that depend on it become available. This continues until all $N$ tasks are placed. Figure~\ref{fig:framework} shows one decision step. At each step a hierarchical policy selects a task and then a machine for it, the environment places the pair and updates the tier occupancy that sets each transfer's cost, and a dense reward on the makespan trains both policies; the policy and its training are described in the subsections that follow.

\subsection{Scheduling as a Markov Decision Process}
\label{sec:mdp}

SCHEMA builds the schedule with reinforcement learning, treating the sequence of placements as a Markov decision process. At each step the \emph{state} $s_k$ holds the part of the schedule built so far, the set of ready tasks (all predecessors complete), the time each machine becomes free, and how full each tier is. Exposing the tier occupancy here is what lets the policy see the congestion its earlier placements have created, rather than a fixed cost.

An \emph{action} $a_k$ places one ready task on one machine. This choice is made in two steps, first selecting which ready task to place and then selecting its machine (Section~\ref{sec:policy}). After the placement, the task's start and finish times are set, its transfers are committed to their tiers, and the tasks that depend on it may become ready.

The \emph{reward} is dense and tied directly to the makespan. Each placement is penalized by the increase in makespan it causes, divided by the number of tasks,
\begin{equation}
        r_k = -\,\frac{C_{\max}^{(k)} - C_{\max}^{(k-1)}}{N},
        \label{eq:reward}
\end{equation}
where $C_{\max}^{(k)}$ is the makespan after $k$ placements, with $C_{\max}^{(0)} = 0$. This reward is a potential-based shaping of the makespan objective.

\begin{proposition}[Reward alignment]
Let $\Phi(s) = -C_{\max}(s)/N$ with $C_{\max}(s_0)=0$, and $r_k = \Phi(s_k) - \Phi(s_{k-1})$. Then (i) $r_k$ is a potential-based shaping reward, so at $\gamma=1$ its optimal policy coincides with that of the terminal makespan reward~\citep{ng1999policy}; and (ii) the undiscounted return telescopes to $\sum_k r_k = -C_{\max}/N$, so maximizing it is equivalent to minimizing the final makespan.
\end{proposition}
\begin{proof}
(i) is the potential-based shaping theorem with potential $\Phi$. For (ii), $\sum_{k=1}^{N}\big(\Phi(s_k)-\Phi(s_{k-1})\big) = \Phi(s_N)-\Phi(s_0) = -C_{\max}/N$.
\end{proof}

Training uses $\gamma=0.99$, a near-one discount that lowers update variance and optimizes a close surrogate of this objective. Dividing by $N$ keeps the reward on a similar scale across graphs of very different size, and giving a signal at every step, rather than once at the end, makes the long horizon easier to learn.

\subsection{Hierarchical Policy}
\label{sec:policy}
Each action places one ready task on one machine. Following prior dual-policy schedulers~\citep{doppler,lera2024multi}, SCHEMA selects a task and then a machine. A task policy $\pi_{\text{task}}$ first selects a task from the ready set, and a machine policy $\pi_{\text{mach}}$ then selects a machine for it. Both are pointer networks~\citep{vinyals2015pointer} that use Transformer self-attention~\citep{vaswani2017attention} over their candidates, so each score is computed in the context of the full set rather than in isolation.

The task policy operates on the ready set $\mathcal{R}$, with a feature vector $x_i$ for each task $i \in \mathcal{R}$. A Transformer encoder maps these to contextual embeddings,
\begin{equation}
    \{h_i\}_{i \in \mathcal{R}} = \mathrm{Encoder}_{\text{task}}\big(\{x_i\}_{i \in \mathcal{R}}\big),
\end{equation}
and a pointer head scores each task and forms a distribution over the ready set,
\begin{equation}
    \pi_{\text{task}}(i) = \frac{\exp(\mathbf{w}^\top h_i)}{\sum_{i' \in \mathcal{R}} \exp(\mathbf{w}^\top h_{i'})},
\end{equation}
from which a task $v^\star$ is sampled.

The machine policy then chooses where to place $v^\star$. Each machine $j$ has a feature vector $y_j$, encoded by a second Transformer,
\begin{equation}
    \{g_j\}_{j=1}^{M} = \mathrm{Encoder}_{\text{mach}}\big(\{y_j\}_{j=1}^{M}\big).
\end{equation}
A query $q = W_q\,\phi(v^\star)$, formed from the selected task’s embedding $\phi(v^\star)$, cross-attends over the machine embeddings,
\begin{equation}
    c = \mathrm{CrossAttn}\big(q,\, \{g_j\}_{j=1}^{M}\big),
\end{equation}
and a pointer scores each machine by its compatibility with this query,
\begin{equation}
    \pi_{\text{mach}}(j) = \frac{\exp(g_j^\top c)}{\sum_{j'=1}^{M} \exp(g_{j'}^\top c)},
\end{equation}
from which a machine $m^\star$ is sampled. Together the two steps define the joint action probability $\pi(v^\star, m^\star \mid s) = \pi_{\text{task}}(v^\star \mid s)\,\pi_{\text{mach}}(m^\star \mid s, v^\star)$, an exact decomposition of the placement rather than an approximation. During training both selections are sampled from these distributions; at evaluation the task and machine with the highest scores are taken, so the resulting schedule is deterministic.

What makes these policies congestion-aware is one feature in particular. Alongside static properties of each task and its earliest start and finish times on a machine, SCHEMA adds the cost of moving the task's incoming data right now, read directly from the current tier occupancy. This tier estimate turns contention from a penalty paid at execution into a signal available at the moment of choice. A placement that would push a transfer onto a slower tier is marked expensive before it is ever made. The task policy sees this signal summarized across machines and the machine policy sees it for each machine, so both levels act on the congestion that earlier placements have created. The full list of features is given in Appendix~\ref{app:features}.

\subsection{Training}
\label{sec:training}

Both policies are trained together with proximal policy optimization (PPO)~\citep{schulman2017proximal}. A single rollout builds the schedule for one graph, and every placement contributes one transition to each policy, the task policy and the machine policy, both carrying the same reward $r_k$ from Section~\ref{sec:mdp}. The two policies share one objective, the final makespan, but keep separate parameters, value estimates, and updates. A separate policy is trained for each workload graph.

For each policy, advantages $\hat{A}_k$ are computed with generalized advantage estimation~\citep{schulman2015high} and normalized over the rollout. The parameters are updated by maximizing the clipped surrogate objective
\begin{equation}
    L(\theta) = \mathbb{E}_k\!\left[\min\!\big(\eta_k(\theta)\,\hat{A}_k,\;
    \mathrm{clip}(\eta_k(\theta),\,1-\epsilon,\,1+\epsilon)\,\hat{A}_k\big)\right],
    \qquad
    \eta_k(\theta) = \frac{\pi_\theta(a_k \mid s_k)}{\pi_{\theta_{\text{old}}}(a_k \mid s_k)}.
\end{equation}
Here $a_k$ is the policy’s own selection, the task for $\pi_{\text{task}}$ and the machine for $\pi_{\text{mach}}$, so each policy is updated on its own action with its own advantage. The full loss adds a value loss, computed from each policy’s own value head, and an entropy bonus to this objective which encourages exploration. The task policy masks any slot that is not a ready task before its softmax, while the machine policy chooses among all machines, since every machine can run the selected task. Each update runs several PPO epochs over minibatches of transitions drawn from the rollout; the minibatch size, epoch count, architecture, and other training hyperparameters are listed in Appendix~\ref{app:hyper}.

\section{Experiments}

\subsection{Setup}
\label{sec:setup}
The experiments use four task graphs that span more than two orders of magnitude in size, listed in Table~\ref{tab:workloads}. This range exercises each method from small graphs, where machines are not scarce, up to one where more than sixteen thousand tasks share a small pool of machines. Two of the graphs come from the Standard Task Graph Set~\citep{tobita2002standard}. The first is the Robot control graph, derived from the Newton--Euler control computation of \citet{Kasahara1985parallel}. The second is the SPEC fpppp graph~\citep{spec1995fpppp}, taken from a quantum-chemistry workload. The other two are a public GEMM graph for general matrix multiplication~\citep{tan_cgra_bench} and a matrix-inversion workload (\textsc{MatInv}), the largest of the four. \textsc{MatInv} originates from a proprietary design and is not publicly released; its structural characteristics are reported in Appendix~\ref{app:data}, and the other three graphs are public. Appendix~\ref{app:data} provides the construction details for the GEMM graph.

\begin{table}[ht]
\centering
\caption{Task-graph workloads and their structure. CCR: average communication cost divided by average computation cost on 32 machines (Appendix~\ref{app:data}).}
\label{tab:workloads}
\small
\begin{tabular}{lrrrrrrl}
\toprule
Workload & \#Tasks & \#Edges & Levels & Mean width & Max width & CCR & Domain \\
\midrule
\textsc{Robot}      & 90     & 135    & 26  & 3.5   & 10    & 1.10 & Robot control         \\
\textsc{SPEC} fpppp & 336    & 1,211  & 17  & 19.8  & 136   & 1.43 & Quantum chemistry     \\
GEMM                & 3,392  & 5,632  & 24  & 141.3 & 1,280 & 3.03 & Matrix multiplication \\
\textsc{MatInv}     & 16,208 & 45,840 & 167 & 97.1  & 1,024 & 7.28 & Matrix inversion      \\
\bottomrule
\end{tabular}
\end{table}

Every graph is scheduled on 32 machines, connected through the tiered interconnect of Section~\ref{sec:setup-method}. Each machine executes one task at a time, and task durations differ across machines. The tier capacities and costs, and the way the machines are grouped and linked, are given in Appendix~\ref{app:platform}.

SCHEMA is compared against nine baselines, covering both classical and learned scheduling. The classical heuristics are HEFT~\citep{heft}, PEFT~\citep{peft}, IPEFT~\citep{ipeft}, and CA-HEFT, a contention-aware variant of HEFT constructed for this study; the learning-based schedulers are READYS~\citep{readys}, Placeto~\citep{placeto}, DeepSoCS~\citep{deepsocs}, Doppler~\citep{doppler}, and GDP~\citep{gdp}. Every learned baseline is trained from scratch under the same conditions as SCHEMA: the same simulator and contention cost model, the same makespan reward, and the same training graphs and machine configuration (Appendix~\ref{app:baselines}). No method is evaluated outside the cost model it was trained on. The baselines retain their published architectures and observation spaces, so the comparison isolates how each design copes with contention, not a difference in training signal.

Each method is measured by the makespan of the schedule it produces, the time at which the last task finishes; lower is better. The makespan of every schedule is computed by the same evaluation function, which applies the computation and communication model of Section~\ref{sec:setup-method} to the placements, so the comparison does not depend on the timing any scheduler used while building its schedule. Each learned method is trained with five random seeds and reported as mean $\pm$ standard deviation across seeds, and SCHEMA produces its schedules with greedy decoding. Because the four graphs differ widely in size, makespans are compared across methods on the same graph, not across graphs. The details of the evaluation function are given in Appendix~\ref{app:sim}.

\subsection{Main Results}
\label{sec:main}

Table~\ref{tab:main} reports the makespan of every scheduler on the four graphs, as mean $\pm$ standard deviation over five seeds for the learned methods. On the two smallest graphs, where machines are not scarce and few transfers overlap, the strongest schedulers are close. On \textsc{Robot}, SCHEMA (739.6) is second only to DeepSoCS (688.2), 7.5\% behind it but ahead of every heuristic, and on \textsc{SPEC} fpppp it is level with the best baseline, 1{,}435 against 1{,}461. With little contention to manage, modeling it brings little benefit, and SCHEMA performs on par with the strongest heuristics and learned schedulers.

The baselines fall into two families, and the split explains the ordering in Table~\ref{tab:main}. The classical heuristics, HEFT, PEFT, and IPEFT, encode the core signals of scheduling, such as computation cost, communication cost, and task priority, in fixed logic that is not tuned to any workload, so they stay competitive across graph shapes and sizes. The learned schedulers, READYS, Placeto, Doppler, and GDP, are built for settings without endogenous contention, where the cost of a transfer is fixed and known in advance. Their policies carry no representation of link occupancy, so even when trained in SCHEMA's contention environment they cannot see the congestion their own placements create, which may explain why they trail SCHEMA on every graph. DeepSoCS is the strongest baseline because it combines the two. It places tasks with the same heuristic rule that HEFT uses and learns only the task ordering with a graph network~\citep{deepsocs}, so it keeps the generality of the heuristic while improving on it on most graphs. The exception is GEMM. Its wide, shallow structure (Table~\ref{tab:workloads}) leaves so many near-independent tasks ready at once that a fixed rank is already close to the best order, so DeepSoCS's learned ordering adds nothing and it falls behind the heuristics. The same structure exposes how much the learned baselines depend on graph shape: the rest fall further still, Doppler most of all, at more than an order of magnitude above the best.

\begin{table}[ht]
\centering
\caption{\textbf{Makespan on four task graphs} (lower is better). Learned methods: mean \textpm\ std over 5 seeds; heuristics are deterministic. \textbf{Bold}: best; \underline{underlined}: second best. \emph{Impr.}: SCHEMA's makespan reduction over the best baseline (positive is better), with propagated std.}
\label{tab:main}
\small
\setlength{\tabcolsep}{4pt}
\begin{tabular}{l *{4}{r@{}l}}
\toprule
Scheduler & \multicolumn{2}{c}{\textsc{Robot}} & \multicolumn{2}{c}{\textsc{SPEC} fpppp}
          & \multicolumn{2}{c}{GEMM} & \multicolumn{2}{c}{\textsc{MatInv}} \\
\midrule
HEFT     & 800\phantom{.0} & & 1,600\phantom{.0} & & 2,751\phantom{.0} & & 33,253\phantom{.0} & \\
CA-HEFT  & 779\phantom{.0} & & 1,589\phantom{.0} & & \underline{2,510}\phantom{.0} & & 30,784\phantom{.0} & \\
PEFT     & 795\phantom{.0} & & 1,594\phantom{.0} & & 2,751\phantom{.0} & & 31,727\phantom{.0} & \\
IPEFT    & 800\phantom{.0} & & 1,581\phantom{.0} & & 2,751\phantom{.0} & & 30,680\phantom{.0} & \\
DeepSoCS & \textbf{688.2} & \textbf{\pmstd{31.8}} & \underline{1,461.2} & \pmstd{39.5} & 4,416.2 & \pmstd{256.8} & \underline{26,948.3} & \pmstd{757.3} \\
Doppler  & 993.4 & \pmstd{43.6} & 1,736.8 & \pmstd{71.7} & 36,125.5 & \pmstd{1,150.2} & 43,195.3 & \pmstd{1,462.7} \\
READYS   & 1,293.2 & \pmstd{19.4} & 1,878.2 & \pmstd{24.8} & 6,571.8 & \pmstd{55.5} & 45,797.8 & \pmstd{971.2} \\
GDP      & 1,175.2 & \pmstd{27.8} & 1,893.4 & \pmstd{45.4} & 6,942.4 & \pmstd{158.7} & 47,808.0 & \pmstd{692.9} \\
Placeto  & 869.0 & \pmstd{108.2} & 1,761.0 & \pmstd{116.9}& 8,084.3 & \pmstd{501.9}& 61,623.0 & \pmstd{1,288.6} \\
\midrule
\textbf{SCHEMA} & \underline{739.6} & \pmstd{17.5} & \textbf{1,435.0} & \textbf{\pmstd{55.7}} & \textbf{2,454.3} & \textbf{\pmstd{116.7}}  & \textbf{22,050.2} & \textbf{\pmstd{1,772.6}} \\
\midrule
Best baseline & 688.2 & \pmstd{31.8} & 1,461.2 & \pmstd{39.5} & 2,510\phantom{.0} & & 26,948.3 & \pmstd{757.3} \\
Impr.\ (\%)   & -7.5 & \pmstd{5.6} & +1.8 & \pmstd{4.6} & +2.2 & \pmstd{4.6} & +18.2 & \pmstd{7.0} \\
\bottomrule
\end{tabular}
\end{table}

The value of modeling contention grows as graphs become larger and more communication-heavy. SCHEMA's margin over the best baseline rises with CCR (Table~\ref{tab:workloads}), from 7.5\% behind on \textsc{Robot} to level on \textsc{SPEC} fpppp and GEMM, within seed variation, and to $18.2\%$ ahead on \textsc{MatInv}. On \textsc{MatInv}, where more than sixteen thousand tasks share the same machines and communication becomes the main cost, SCHEMA reaches 22{,}050.2: 4{,}898 below the best baseline, 28.4\% below the contention-aware CA-HEFT, and about a third below HEFT. Once communication dominates, the schedulers that were within reach on the small graphs fall far behind.

These gains are not specific to one platform. When the tier capacity or the number of machines changes, SCHEMA is compared against CA-HEFT, the only baseline that itself accounts for contention and therefore the most direct test of whether SCHEMA's advantage comes from handling contention better; SCHEMA outperforms it in all seven configurations tested (Appendix~\ref{app:sensitivity}). SCHEMA is also practical to use: on \textsc{MatInv}, it trains faster per episode than Doppler, READYS, and Placeto, and schedules the whole graph in time within the range of the classical heuristics (Appendix~\ref{app:cost}).

\subsection{Why Modeling Contention Matters}
\label{sec:contention}
Table~\ref{tab:main} shows that SCHEMA's advantage over the schedulers that treat communication as a fixed cost grows {with the communication load of the graph, measured by CCR (Table~\ref{tab:workloads}),} and is largest on \textsc{MatInv}. This section explains the reason. Treating transfer costs as fixed is accurate only when transfers rarely compete for the same tiers. On \textsc{MatInv}, where many tasks share few machines, that assumption breaks down as communication grows, and the fixed-cost estimate of makespan falls further and further below the truth.

To measure this, HEFT, a scheduler that treats transfer costs as fixed, produces a schedule on \textsc{MatInv}, which is then evaluated in two ways without changing any of its placements. The \emph{believed} makespan is the value HEFT computes under fixed transfer costs. The \emph{realized} makespan is the value of the same schedule under the full contention model, where data occupies capacity-limited tiers until it is consumed and moves to a higher-cost tier when a tier is full. Because the schedule never changes, the gap between the two reflects only whether contention is counted. This is repeated across a range of CCR values, increased by scaling the data volume on every edge while the graph structure and task durations stay fixed, so that only communication changes. {This experiment isolates the mechanism; SCHEMA's resulting advantage is reported in Table~\ref{tab:main}.}

\begin{figure}[ht]
\centering
\includegraphics[width=0.5\textwidth]{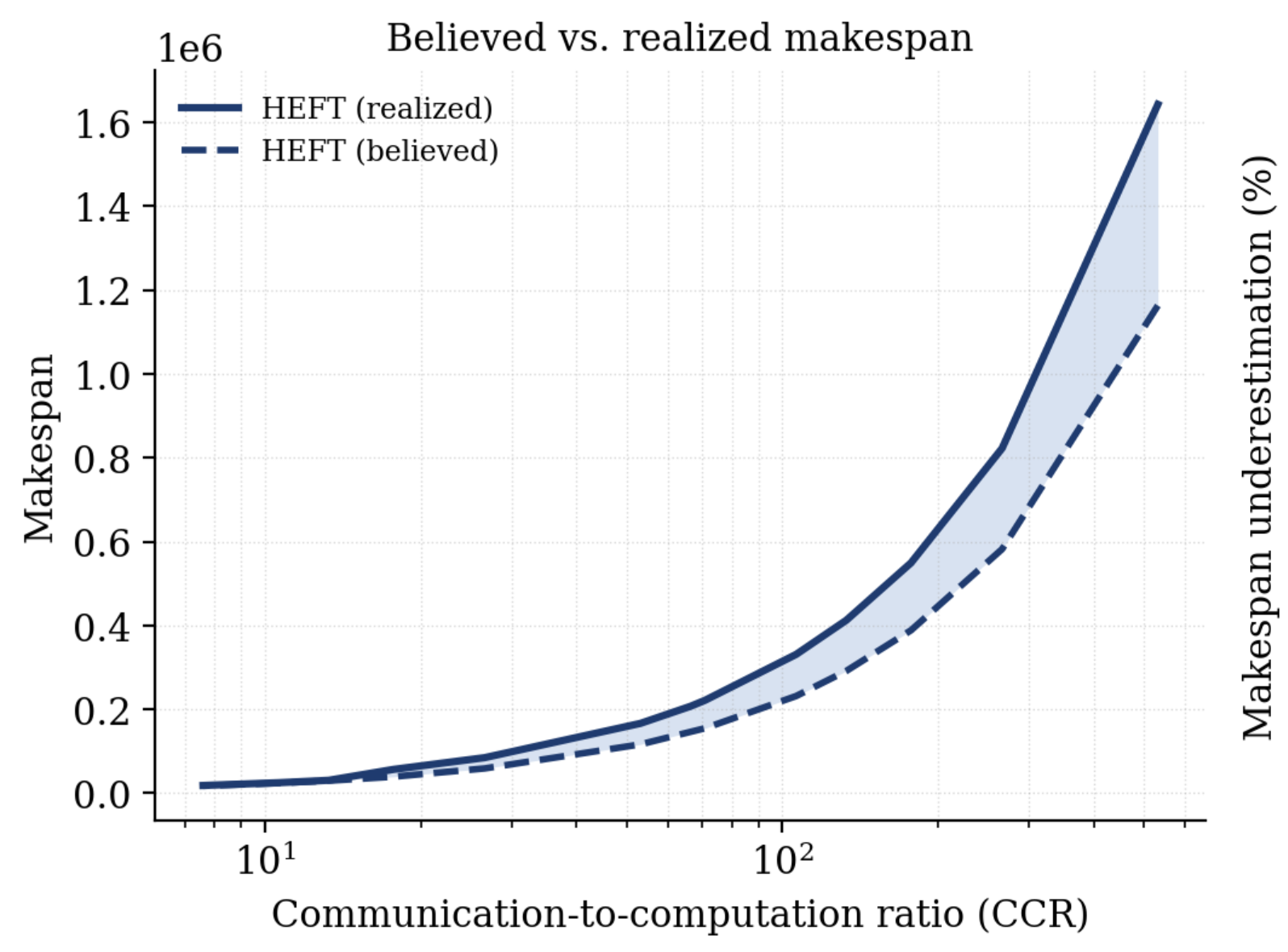}
\caption{Believed and realized makespan of the same HEFT schedule on \textsc{MatInv} as CCR increases. The schedule never changes; the gap measures only the effect of contention.}
\label{fig:diagnostic}
\end{figure}

Figure~\ref{fig:diagnostic} shows the result. At low CCR, the believed and realized makespans stay close: few transfers overlap, contention is rare, and the fixed-cost estimate holds. As CCR grows, the two pull apart, and the error grows steadily rather than settling into a fixed offset. {The same effect reaches a learned scheduler in two ways. Trained under fixed costs, as in the original setting of most learned baselines, its value function learns from makespans that underestimate the truth. Trained under contention but without observing it, it sees the realized cost but not its cause, and cannot tell which of its placements created the congestion. Both effects are strongest on large, communication-heavy graphs such as \textsc{MatInv}. SCHEMA addresses both at their source: contention is part of its environment, so its training signal reflects the realized makespan, and part of its observation, so it can see the occupancy that its own placements create.}

\subsection{Ablation Studies}
\label{sec:ablation}
This section measures how much each part of SCHEMA contributes by removing one part at a time and retraining. The three parts are the congestion in the environment, the tier-estimation features that make it visible to the policy, and the two-level structure of the policy. {The ablations are run on \textsc{MatInv} and SPEC (fpppp), both on 32 machines,} and makespan is reported in Table~\ref{tab:ablation}.

The first ablation removes congestion from the environment, so the policy trains with every transfer priced as a fixed cost. Section~\ref{sec:contention} shows, on a fixed schedule, that ignoring contention produces an error that grows as contention rises. This ablation measures what that costs once a policy is trained without it. Evaluated under the true dynamics, \textsc{SCHEMA-Static} reaches a makespan 61.7\% higher than the full model on \textsc{MatInv}, because it has learned to plan around costs that no longer hold once transfers compete for {tier capacity}. Without the congestion model, \textsc{SCHEMA-Static} falls behind even the classical heuristics of Table~\ref{tab:main}{, on both graphs}, showing that the environment, not the architecture alone, is what makes the learned scheduler effective.

The second ablation, \textsc{SCHEMA-NoTier}, {keeps congestion in the environment but removes the tier-estimation features from the policy's input, so the agent trains and tests under the identical contention cost model yet cannot see which tier a transfer takes. On \textsc{MatInv} its makespan rises from 22{,}050.2 to 35{,}326.2, behind HEFT, PEFT, and IPEFT and within the baseline range (Table~\ref{tab:main}). The two-level attention architecture alone does not account for the result: on the most contended graph, stripped of contention awareness, the same network is no better than a classical heuristic.}

The third ablation, \textsc{SCHEMA-Flat}, replaces the two-level policy with a single flat policy that scores task and machine together, removing the task-then-machine split. Retrained under the same conditions, it reaches a makespan 50.7\% higher than the full model on \textsc{MatInv}. The joint choice over all ready tasks and machines is a much larger space and is harder to learn on a graph of this size.

\begin{table}[ht]
\centering
\caption{Ablation on \textsc{MatInv} and SPEC (fpppp); each variant removes one component and is retrained. Mean\,$\pm$\,std over 5 seeds; $\Delta$: change relative to full \textsc{SCHEMA}.}
\label{tab:ablation}
\small
\setlength{\tabcolsep}{4pt}
\begin{tabular}{l r@{}l r@{}l r@{}l r@{}l}
\toprule
 & \multicolumn{4}{c}{\textsc{MatInv}} & \multicolumn{4}{c}{\textsc{SPEC} fpppp} \\
\cmidrule(lr){2-5} \cmidrule(lr){6-9}
Variant & \multicolumn{2}{c}{Makespan} & \multicolumn{2}{c}{$\Delta$ (\%)} & \multicolumn{2}{c}{Makespan} & \multicolumn{2}{c}{$\Delta$ (\%)} \\
\midrule
\textbf{SCHEMA} (full)                          & \textbf{22,050.2} & \textbf{\pmstd{1,772.6}} & \multicolumn{2}{c}{---} &  \textbf{1,435.0} & \textbf{\pmstd{55.7}} & \multicolumn{2}{c}{---} \\
\quad \textsc{SCHEMA-Static} (no congestion)    & 35,660.2 & \pmstd{2,533.5} & +61.7 & \pmstd{17.4} & 1,754.6 & \pmstd{71.5} & +22.3  & \pmstd{6.9}\\
\quad \textsc{SCHEMA-NoTier} (no tier features) & 35,326.2 & \pmstd{4,761.3} & +60.2 & \pmstd{25.1} & 1,517.2 & \pmstd{30.3} &  +5.7  & \pmstd{4.6}\\
\quad \textsc{SCHEMA-Flat} (no hierarchy)       & 33,237.8 & \pmstd{5,170.7} & +50.7 & \pmstd{26.4} & 1,627.8 & \pmstd{94.5} & +13.4 & \pmstd{7.9}\\

\bottomrule
\end{tabular}
\end{table}

The same ablations on \textsc{SPEC} fpppp confirm the pattern at a smaller scale. Every variant again falls behind the full model, and removing congestion from the environment is again the most damaging change, raising makespan by 22.3\%; the flat policy costs 13.4\% and removing the tier features 5.7\%, within seed variation. The gaps are smaller because fpppp is smaller and less communication-heavy (Table~\ref{tab:workloads}), so there is less contention to manage, which is the same trend as Section~\ref{sec:contention} and Table~\ref{tab:main}. Each part therefore contributes on its own, and all three are needed to schedule the large, contended workloads SCHEMA is built for.

\section{Conclusion}
\label{sec:conclusion}

Scheduling large task graphs on a small pool of machines is dominated by communication, and when machines are scarce the cost of communication is endogenous, set by the scheduler's own earlier placements. This work introduced SCHEMA, a reinforcement-learning scheduler that makes this contention part of the environment and learns a two-level policy over it, first selecting a task and then a machine, with a tier estimate that lets each decision see the congestion it would create. On small graphs, where machines are not scarce and contention is mild, SCHEMA is competitive with the strongest classical and learned schedulers. {As graphs grow larger and more communication-heavy, its advantage widens: on \textsc{MatInv}, the largest and most contended graph with 16{,}208 tasks, it reduces makespan by 18.2\% over the best baseline and by 28.4\% over the contention-aware CA-HEFT. When the platform's tier capacity or machine count changes, it outperforms CA-HEFT in all seven configurations tested.} Ablations on two graphs show that the congestion-aware environment, the tier-estimation features, and the two-level policy each contribute on their own.

These results come from simulation, on a platform model built to mirror a realistic hardware setup and checked against a more detailed SystemC model (Appendices~\ref{app:platform} and~\ref{app:sim}), with one interconnect family varied in tier capacity and machine count. Evaluating SCHEMA on real hardware and across a wider range of interconnect structures, and training a single policy that transfers across machine counts without retraining, are left to future work.

\subsection*{AI Use Statement}
LLM assistants were used selectively to refine the wording and improve the clarity of certain sentences and paragraphs. The manuscript remains predominantly human-authored, and all content, including text revised with LLMs, was carefully reviewed and verified by the authors. LLMs were not involved in the conception of the research, experimental design, data analysis, interpretation of results, or the formulation of scientific conclusions.

\subsection*{Ethics Statement}
This work does not involve human participants, personally identifiable information, or sensitive personal data. {The \textsc{MatInv} workload originates from a proprietary design and is released only as an anonymized task graph that contains no proprietary information, in accordance with applicable confidentiality and organizational requirements.} The study focuses on reinforcement learning for computational kernel optimization, and the authors are not aware of specific ethical risks arising from the methodology or experimental setting beyond those generally associated with the responsible development and deployment of machine-learning systems.

\subsection*{Reproducibility Statement}
The paper describes SCHEMA's architecture, training procedure, hyperparameters, and evaluation methodology in the detail needed to re-implement it. ROBOT, SPEC fpppp, and GEMM are public, with the construction of GEMM documented in Appendix~\ref{app:data}; \textsc{MatInv} originates from a proprietary design, and its structural characteristics are reported in the same appendix.

\subsection*{Author Contributions}
All authors contributed to the conceptualization and development of the proposed methodology. The authors jointly designed the experiments, analyzed the results, and contributed to writing and revising the manuscript.

\bibliography{iclr2027_conference}
\bibliographystyle{iclr2027_conference}

\appendix

\section{Policy Features}
\label{app:features}

For each pairing of a ready task and a machine, a feature vector of nine values is formed. Five are static properties of the task, computed once from the graph and reused throughout:
\begin{itemize}
    \item The task's duration, normalized by the largest task duration;
    \item Its topological level, normalized by the depth of the graph;
    \item Its number of successors, normalized by the number of tasks;
    \item Its number of predecessors, normalized by the number of tasks;
    \item The number of paths passing through it, normalized by the largest such count over all tasks.
\end{itemize}
The other four depend on the current partial schedule:
\begin{itemize}
    \item The earliest time the task could start on that machine;
    \item The earliest time it could finish there, its start time plus its duration on that machine;
    \item The largest transfer cost its incoming data would incur under the current tier occupancy, the tier estimate of Section~\ref{sec:policy};
    \item The fraction of the task's predecessors already placed on that machine.
\end{itemize}
The first three of these are normalized by the graph's maximum upward rank.

The task policy acts on a summary of these features across machines, taking their minimum and mean, giving eighteen values per ready task, together with three global features of the partial schedule: 
\begin{itemize}
    \item The fraction of tasks currently ready;
    \item The fraction not yet placed;
    \item The current makespan normalized by the graph's maximum upward rank.
\end{itemize}
The machine policy acts on the same nine features evaluated for the selected task at each machine, of which the five static features are shared across machines and the other four vary by machine, together with that task's eighteen-value summary used as the query. The availability of each machine is carried by the earliest-start feature rather than as a separate input.

\section{Training Details}
\label{app:hyper}

Both policies use the same encoder backbone and training settings, listed in Table~\ref{tab:hyper}. Each is trained with its own optimizer on the shared reward of Section~\ref{sec:mdp}. 

\begin{table}[ht]
\centering
\caption{Architecture and training hyperparameters.}
\label{tab:hyper}
\small
\begin{tabular}{lc}
\toprule
Setting & Value \\
\midrule
Embedding dimension        & 128 \\
Attention heads            & 4 \\
Transformer layers         & 4 \\
Feedforward multiplier     & 2 \\
\midrule
Discount $\gamma$          & 0.99 \\
GAE $\lambda$              & 0.95 \\
Clip $\epsilon$            & 0.2 \\
Value coefficient          & 0.5 \\
Entropy coefficient        & 0.01 \\
Gradient clip              & 0.5 \\
Learning rate              & $3 \times 10^{-4}$ \\
PPO epochs                 & 4 \\
Minibatch size             & 64 \\
Training episodes          & 1000 \\
Training seeds             & 5 \\
Evaluation decoding        & greedy \\
\bottomrule
\end{tabular}
\end{table}

\section{Workload Statistics}
\label{app:data}

\subsection{GEMM}

The General Matrix Multiplication (GEMM) workload is derived from the integer {GEMM} kernel provided in CGRA-Bench~\citep{tan_cgra_bench}, itself based on the PolyBench/C GEMM benchmark. 
For the experimental workload considered here, the kernel computes a standard matrix product $C_{8\times8}=A_{8\times20} \cdot B_{20\times8}$, resulting in 1,280 Multiply-Accumulate (MAC) operations. 
The kernel is compiled using LLVM~12~\citep{llvm12} with vectorization disabled, and the corresponding data-flow graph is generated using CGRA-Mapper~\citep{tan2020opencgra}. The resulting graph contains 3,392 operation nodes and 5,632 dependency edges.

\subsection{\textsc{MatInv}}

\textsc{MatInv} is a matrix-inversion kernel for a 32\(\times\)32 matrix, compiled into a weighted directed acyclic graph, where nodes are computational tasks and edges are precedence constraints from data dependencies. The graph has 16{,}208 tasks and 45{,}840 edges, with a single entry task and 992 terminal tasks. Its longest dependency chain is 167 tasks, while the widest level holds 1{,}024 tasks. The graph is therefore deep but also wide, with large parts of the computation free to run in parallel.

The graph is moderately connected. The mean in-degree and out-degree are both 2.83, and the maximum in-degree is only 3. The out-degree is highly right-skewed. The median task has one successor, 90\% of tasks have at most two, and a few have many more, up to 94. A small number of high-fan-out tasks therefore feed data to many others.

With task durations included, the computation-only critical path (CP) is 1{,}752 time units and the total computational work $W$ is 68{,}152 units. The ratio of work to critical path measures the average parallelism of the computation~\citep{he2010cilkview},
\[
    \frac{W}{CP} = \frac{68{,}152}{1{,}752} \approx 38.9,
\]
so, ignoring communication, scheduling overhead, and the limited number of machines, the structure permits a speedup of at most about $38.9\times$.

Communication is also a large part of the workload. The CCR is $7.28$, which marks a communication-heavy workload.

\begin{table}[ht]
\centering
\caption{Structural and weighted characteristics of the \textsc{MatInv} task graph.}
\label{tab:matinv_dag}
\small
\begin{tabular}{lrl}
\toprule
\textbf{Characteristic} & \textbf{Value} & \textbf{Definition} \\
\midrule
Tasks, $|V|$                         & 16{,}208 & Number of vertices \\
Dependency edges, $|E|$              & 45{,}840 & Number of directed precedence edges \\
Entry tasks                          & 1        & $\left|\{v : \deg^{-}(v)=0\}\right|$ \\
Terminal tasks                       & 992      & $\left|\{v : \deg^{+}(v)=0\}\right|$ \\
Longest dependency chain             & 167      & $\max_{p\in\mathcal{P}} |p|$ \\
Widest level                         & 1{,}024  & Most tasks at any longest-path level \\
Mean in-/out-degree                  & 2.83     & $|E|/|V|$ \\
Maximum in-degree                    & 3        & $\max_v \deg^{-}(v)$ \\
Maximum out-degree                   & 94       & $\max_v \deg^{+}(v)$ \\
Out-degree $p_{50}/p_{90}/p_{95}/p_{99}$ & 1 / 2 / 9 / 32 & Percentiles of $\{\deg^{+}(v)\}$ \\
Critical path, $CP$                  & 1{,}752  & $\max_{p\in\mathcal{P}} \sum_{v\in p} w_v$ \\
Total work, $W$                      & 68{,}152 & $\sum_{v\in V} w_v$ \\
Average parallelism                  & 38.9     & $W/CP$ \\
CCR                                  & 7.28   & $\dfrac{\frac{1}{|E|}\sum_{(u,v)\in E} d_{uv}\bar{c}_{\mathrm{tr}}}{\frac{1}{|V|}\sum_{v\in V} w_v}$ \\
\bottomrule
\end{tabular}
\end{table}

In the table, $w_v$ is the computation duration of task $v$, $d_{uv}$ the data size sent along dependency $(u,v)$, and $\bar{c}_{\mathrm{tr}}$ the mean cross-machine transfer cost. The CCR compares the mean communication cost of a dependency with the mean computation cost of a task~\citep{jiang2014dag}, and does not depend on any schedule.

The longest-path level of a task $v$ follows the standard notion of DAG depth~\citep{blelloch1999provably},
\[
    \ell(v) =
    \begin{cases}
        1, & \text{if } \mathrm{pred}(v)=\emptyset,\\
        1 + \displaystyle\max_{u\in\mathrm{pred}(v)} \ell(u), & \text{otherwise}.
    \end{cases}
\]

\section{Platform Configuration}
\label{app:platform}

The machines are divided into groups of equal size. Data moves between machines through memory tiers whose cost reflects the access latency and energy of the underlying storage and, for the machine-to-machine tier, the physical distance between the two machines. Which tier a transfer can use is decided by the relationship between the machine that produces the data and the machine that reads it. There are four tiers, from cheapest to most costly:

\begin{itemize}
    \item \textsc{local} — predecessor and successor tasks are on the same machine, so the data stays on it; with dedicated read and write ports it is the cheapest to move.
    \item \textsc{m2m} — the two machines are joined by a direct link. In the model this link is a shared local store whose write port is dedicated to the source machine and whose read port to the destination. The cost of this tier is set per linked pair, and since a link's cost reflects the physical distance between the two
    machines, a direct link between distant machines can be more expensive than the tier it would otherwise use (\textsc{group} within a group, \textsc{global} across groups), in which case that cheaper tier is used instead.
    \item \textsc{group} — the two machines are in the same group but not directly linked, so the data moves through the shared memory of that group. This memory is banked, one bank per machine with a dedicated write port, and a shared bus connects every machine in the group to the read ports. Because the read bus is shared, simultaneous requests collide, and the model dynamically raises the \textsc{group} cost when they do.
    \item \textsc{global} — a tier of unlimited capacity and highest cost, reached over top-level shared read and write buses. As with the \textsc{group} tier the bus is shared — here by all machines — so simultaneous requests collide and further raise the \textsc{global} cost. It carries data between machines in different groups and takes any transfer whose cheaper tiers are all full. {Because its capacity is unlimited, a transfer always has an available tier, so any schedule is guaranteed to execute.}
\end{itemize}

Each relationship determines which tiers a transfer may use. Among those tiers, a transfer takes the cheapest one that currently has room, and moves to the next cheapest when that tier is full. Because the cost of the \textsc{m2m} tier is set per linked pair, a directly linked pair uses \textsc{m2m} only when it is cheaper than its other options; otherwise the cheaper tier is used. The tiers available to each relationship are:

\begin{itemize}
    \item same machine: \textsc{local}, \textsc{group}, \textsc{global}
    \item same group, directly linked: \textsc{m2m}, \textsc{group}, \textsc{global}
    \item same group, not linked: \textsc{group}, \textsc{global}
    \item different group, directly linked: \textsc{m2m}, \textsc{global}
    \item different group, not linked: \textsc{global}
\end{itemize}

{Contention therefore arises in two ways. A transfer escalates to a more expensive tier when its cheaper tiers are full, so placements that crowd a tier raise the cost of later transfers; and on the shared buses — the group tier’s read bus and the global tier’s read and write buses — simultaneous requests collide and dynamically raise that tier’s cost. To keep bus access fair, collision detection follows a first-come-first-served scheme that charges the same number of cycles to every machine on a shared bus, independent of its physical distance to the arbiter; otherwise a nearer machine would receive an implicit advantage.}

Table~\ref{tab:tiers} lists the capacity $\kappa_t$ and per-unit cost $\rho_t$ of each tier. The capacity is the number of transfers a tier holds at once; every tier except \textsc{global} is limited, which is what forces escalation under load. The per-unit cost is a relative measure of the tier’s access latency and energy. \textsc{LOCAL}, \textsc{GROUP}, and \textsc{GLOBAL} have a single cost each; the \textsc{M2M} cost is set per linked pair to capture distance and is given in Table~\ref{tab:m2m}.

\begin{table}[ht]
\centering
\caption{Tier capacities and per-unit costs.}
\label{tab:tiers}
\small
\begin{tabular}{lcc}
\toprule
Tier & Capacity $\kappa_t$ & Per-unit cost $\rho_t$ \\
\midrule
\textsc{local}  & 64 & 2 \\
\textsc{m2m}    & 8 & per linked pair \\
\textsc{group}  & 32 & 10 \\
\textsc{global} & $\infty$ & 40 \\
\bottomrule
\end{tabular}
\end{table}

{The cost of an \textsc{M2M} link grows with the squared grid distance between its two machines, so in-grid neighbors are cheap and the wrap-around links are expensive; Table~\ref{tab:m2m} lists the values.}

\begin{table}[ht]
\centering
\caption{Per-pair \textsc{m2m} link costs. Machine $i$ is at grid position
$(\lfloor i/8\rfloor, i \bmod 8)$ and links to $(i{+}1)\bmod 32$ and
$(i{+}8)\bmod 32$; the cost is $\rho_{\textsc{m2m}}(i,j)=2+(\Delta\text{row}^2+\Delta\text{col}^2)$.}
\label{tab:m2m}
\small
\begin{tabular}{llccc}
\toprule
Link type & Examples & $\Delta\text{row}^2+\Delta\text{col}^2$ & Cost & \# links \\
\midrule
Adjacent (same/next row)      & $0\to1,\; 0\to8$        & 1  & 3  & 52 \\
Vertical wrap (row 3$\to$0)   & $24\to0,\; 31\to7$      & 9  & 11 & 8  \\
Group boundary (col 7)        & $7\to8,15\to16,23\to24$ & 50 & 52 & 3  \\
Full wrap                     & $31\to0$                & 58 & 60 & 1  \\
\bottomrule
\end{tabular}
\end{table}

\begin{figure}[ht]
\centering
\includegraphics[width=0.6\textwidth]{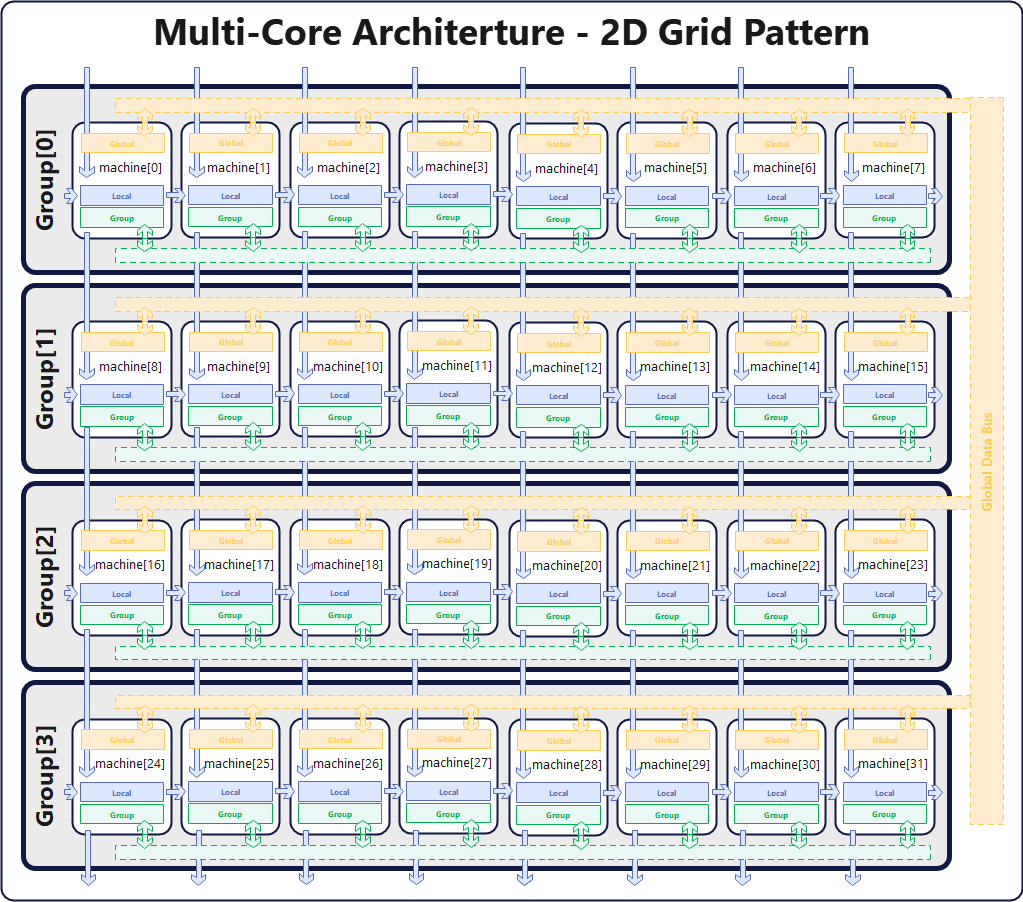}
\caption{The 32-machine configuration used in the experiments.}
\label{fig:topology}
\end{figure}

{The machine configuration used in the experiments places 32 machines on a $4\times8$ grid, in four groups of eight (one group per row), joined by 64 directed machine-to-machine links (Figure~\ref{fig:topology}). Each machine $i$ has two outgoing links: one to the next machine in index order, $(i{+}1)\bmod 32$, which forms a one-way loop over all 32 machines, and one to $(i{+}8)\bmod 32$, the machine one row below, wrapping from the last row to the first. Every machine thus has two ingress and two egress links.}

\section{Baseline Details}
\label{app:baselines}
All baselines are run on the same task graphs and machine configurations as SCHEMA, and their resulting schedules are scored by the same evaluation function (Appendix~\ref{app:sim}). For learned baselines, quantities required by a method that have a direct counterpart in the environment are supplied from the same underlying computation and communication model; proxy features are not introduced for quantities that have no corresponding notion in this study's setting.

\paragraph*{Classical heuristics.}
HEFT, PEFT, and IPEFT are implemented following their original descriptions~\citep{heft,peft,ipeft}. All three assume contention-free communication, so each receives as its communication input the static per-edge transfer cost of Eq.~\eqref{eq:static-cost}: the cost of a transfer on its cheapest tier under no load. Each heuristic builds its schedule under this static cost, and the schedule is then replayed through the evaluation function, which measures its true makespan under contention. This matches how the methods are intended to be used and mirrors the diagnostic of Section~\ref{sec:contention}.

\paragraph*{Contention-aware HEFT (CA-HEFT).}
CA-HEFT extends HEFT with the capacity-limited communication model of Appendix~\ref{app:platform}, isolating the gain from accounting for contention during scheduling. It keeps HEFT's static upward-rank priorities, task order, earliest-finish-time criterion, and insertion-based scheduling, so contention affects where a task is placed but not when it is selected. For each candidate machine, every incoming dependency reserves the lowest-cost eligible tier with free capacity, moving up a tier when one is full; reservations persist from the predecessor's completion until the successor starts, so earlier placements raise the cost of later ones. Since tier availability depends on the start time and vice versa, the two are updated alternately until they stabilize, and the task goes to the machine with the earliest finish time (ties broken by earlier start, then lower machine index). The schedule is then replayed through the evaluation function.

\paragraph*{Learning-based schedulers.}
READYS, Placeto, DeepSoCS, Doppler, and GDP are implemented from their published methods and released implementations where available~\citep{readys,placeto,deepsocs,doppler,gdp}. {Each method keeps its published policy architecture and action space; only the interface needed to operate on the workload graphs and machine configurations is changed. Every learned baseline is trained from scratch inside the same tiered environment as SCHEMA, under the identical contention cost model and makespan reward, on the same training graphs and machine configuration, and for a comparable training budget. No method is trained under its own contention-free objective and then evaluated here; every method is trained and evaluated under the same cost model, so differences in the methods' original communication or execution models do not affect the comparison. The schedule or placement each method produces is replayed through the evaluation function of Appendix~\ref{app:sim}, and this replayed makespan is the reported value.}

{For Placeto and GDP, which output a placement but no execution order, the per-machine task order is taken by ready time: the moment all of a task's predecessors have finished and their data has arrived.}

{For Doppler, which selects an operation (SEL) and its device (PLC) but leaves execution order to an asynchronous runtime, the schedule is recovered from the lowest-cost episode: the device assignments give the task-to-machine mapping, and SEL's operation-selection sequence gives the explicit order supplied to the evaluator, the ordering signal Doppler's own policy produces rather than an external heuristic. Both are mapped to the original workload identifiers, the schedule is validated against DAG precedence, and it is replayed without reordering. Doppler's Stage-I imitation learning and Stage-II simulation-based RL are run in this tiered environment under the same makespan reward, and Stage III is omitted: it fine-tunes on feedback from real GPU execution through the Einsummable engine, a hardware-in-the-loop step outside the scope of this simulation study, and including it would give Doppler real-hardware feedback no other baseline receives.}

{For Placeto, a single placement sweep is used. Placeto revisits nodes sequentially and updates their device assignments; the original formulation uses one pass per episode, while the NeurIPS version allows $n$ passes, with $n$ a tunable hyperparameter~\citep[Sec.~2.1]{placeto}. Here $n=1$. Because the adaptation decides per individual task node rather than over grouped operations, one sweep on \textsc{MatInv} already requires 16{,}208 placement decisions and two would require 32{,}416; $n=1$ keeps episode lengths tractable on the large DAGs, though additional sweeps could refine placement. All other hyperparameters follow the corresponding paper or released implementation unless stated otherwise.}

\section{Evaluation Function}
\label{app:sim}
Given a workload $G$, a task-to-machine schedule $\sigma$, and a platform configuration describing the available machines and resource tiers, the {evaluation function replays} the schedule against a stateful representation of the multi-machine platform. {The schedule is a single sequence of placements $\sigma[k]=(v,m)$, each assigning task $v$ to machine $m$, together with the tier $\tau_{uv}$ the scheduler assigns to each input transfer. SCHEMA assigns these tiers itself, from its tier-estimation features, and the evaluator uses them as given — even when SCHEMA’s coarser view led it to a tier the realized timing cannot honor. The baselines assign no tiers, so the evaluator assigns their transfers by the cheapest-available rule of ~\eqref{eq:tier-select}. The evaluation function then processes the placements in the given order, applying no ordering or tie-breaking decisions of its own.}

{The evaluation function is a simulator of the target hardware: it models fine-grained effects — the bus collision of Appendix~\ref{app:platform}, the overflow penalty when an assigned tier cannot be met, and the three-stage pipeline below — so that measured makespans reflect how the hardware actually behaves. The scheduler does not reason at this level of detail; it acts on the coarser tier model, and the evaluator realizes each schedule under this finer hardware model.}

To be more specific, the evaluation maintains a \emph{platform context} $\Psi$ containing the finish times and machine assignments of evaluated tasks, the availability times and timers of each machine, and the data held in each resource tier. For each placement, the model uses this context to determine when the task's inputs become available, when execution can begin, and when its outputs can be stored, accounting for the communication costs and tier capacities defined in Table~\ref{tab:tiers}. The resulting state changes are then recorded in $\Psi$. By retaining this updated context, the evaluator can also continue from an existing platform state when invoked iteratively. Formally, one evaluation step is expressed as
\[
\bigl(C_{\max}^{(k)},\ \Psi^{(k)}\bigr) \;=\; f\bigl(\sigma[k],\ G,\ P,\ \Psi^{(k-1)}\bigr),
\]
where $f$ represents one iteration of the main loop in Algorithm~\ref{alg:eval}, $\Psi^{(k)}$ is the platform context after evaluating placement $k$,  $P$ the fixed platform configuration, and $C_{\max}^{(k)}$ is the makespan accumulated so far.

Algorithm~\ref{alg:eval} details the complete procedure: starting from an idle platform $\Psi^{(0)}$, it evaluates the $N$ placements in sequence and returns the final makespan $C_{\max}=C_{\max}^{(N)}$ together with the resulting platform context.

\begin{algorithm}[!tp]
\footnotesize
\caption{Task Map \& Schedule Evaluation}
\label{alg:eval}
\begin{algorithmic}[1]
\setlength{\baselineskip}{1.1\baselineskip} 

\Require Workload $G = (V, E)$ with $N = |V|$ tasks
\Statex \hspace{\algorithmicindent} $w_v$: execution time of task $v$
\Statex \hspace{\algorithmicindent} $\pred(v)$, $\succc(v)$: input sources and output destinations of $v$
\Statex \hspace{\algorithmicindent} $d_{uv}$: data size of edge $(u,v)$
\Require Schedule $\sigma$: $\sigma[k] = (v, m)$ maps task $v$ on machine $m$
\Statex \hspace{\algorithmicindent} $\tau_{uv}$: tier assigned to store the data of edge $(u,v)$
\Require Tiers $t \in \{\textsc{local}, \textsc{m2m}, \textsc{group}, \textsc{global}\}$:
         capacity $\kappa_t$, cost $\rho_t$
\Statex \textbf{State} (platform context $\Psi$):
\Statex \hspace{\algorithmicindent} $f_v$, $m_v$: finish time and machine of task $v$
\Statex \hspace{\algorithmicindent} $A^{\mathrm{F}}_m$, $A^{\mathrm{X}}_m$, $A^{\mathrm{S}}_m$:
        availability of the fetch, exec, store stages of machine $m$
\Statex \hspace{\algorithmicindent} $\theta_m$: timer of machine $m$
\Statex \hspace{\algorithmicindent} $\psi_t$: data held in tier $t$, with occupancy $o_t$
\Ensure Makespan $C_{\max}$ and platform context $\Psi$

\Statex
\Stage{Initialization ($\Psi^{(0)}$: idle platform)}
\State $f_v \gets 0 \quad \forall v \in V$
      \Comment{all tasks pending}
\State $A^{\mathrm{F}}_m, A^{\mathrm{X}}_m, A^{\mathrm{S}}_m \gets 0,\;\; \theta_m \gets 0 \quad \forall m$
      \Comment{all machines idle}
\State $\psi_t \gets \emptyset \quad \forall t$
      \Comment{all tiers empty}

\Statex
\For{$k = 1, \dots, N$}
    \State $(v, m) \gets \sigma[k]$
          \Comment{task and its machine}
    \State $s^{\mathrm{F}}_v \gets 0$
    \Stage{Fetch Stage}
    \ForAll{$u \in \pred(v)$}
        \State retrieve $f_u$, $m_u$, $\tau_{uv}$
              \Comment{availability and location}
    \EndFor
    \ForAll{$u \in \pred(v)$}
        \If{$v$ is the last successor of $u$ reading from $\tau_{uv}$}
            \State release the data of $u$ from $\psi_{\tau_{uv}}$
        \EndIf
        \State $s^{\mathrm{F}}_v \gets \max\bigl(f_u,\; A^{\mathrm{F}}_m, s^{\mathrm{F}}_v  \bigr)$

        \State $c_{uv} \gets \rho_{\tau_{uv}}\, d_{uv}$ \Comment{transfer cost}
        \State $a_{uv} \gets f_u + c_{uv}$
              \Comment{arrival on $m$}
    \EndFor
        \Statex ~
    \Stage{Execute Stage}
    \State $s^{\mathrm{X}}_v \gets \max\bigl(\max_{u \in \pred(v)} a_{uv},\; A^{\mathrm{X}}_m\bigr)$
          \Comment{inputs ready, stage free}
    
    \Statex ~
    \Stage{Store Stage}
    \State $f_v \gets \max\bigl(s^{\mathrm{X}}_v + w_v,\; A^{\mathrm{S}}_m\bigr)$
    \ForAll{$x \in \succc(v)$}
        \State $\psi_{\tau_{vx}} \gets \psi_{\tau_{vx}} \cup \{(v, x)\}$
        \If{$o_{\tau_{vx}} > \kappa_{\tau_{vx}}$}
            \State $f_v \gets f_v + \beta$
                  \Comment{overflow penalty}
        \EndIf
    \EndFor
    \Statex ~
    \Stage{Task Evaluation Complete}
    \State $m_v \gets m$
    \State $(A^{\mathrm{F}}_m,\, A^{\mathrm{X}}_m,\, A^{\mathrm{S}}_m) \gets (s^{\mathrm{F}}_v,\; s^{\mathrm{X}}_v + w_v,\; f_v)$
      \Comment{save context of $m$ for the next task}
    \State $\theta_m \gets f_v$
\EndFor

\Statex
\State $C_{\max} \gets \max_m \theta_m$
\State \Return $(C_{\max}, \Psi)$
\end{algorithmic}
\end{algorithm}

Each machine is modeled as a three-stage pipeline: fetch, execute, and store, corresponding to input retrieval, task execution, and output storage, respectively. Separate availability times $A^{\mathrm{F}}_m$, $A^{\mathrm{X}}_m$, and $A^{\mathrm{S}}_m$ track the stages independently, allowing the model to represent overlapping operations across tasks, such as fetching inputs for one task while executing another and storing the outputs of a third.

For a task $v$ assigned to machine $m$, the \emph{fetch stage} first computes the fetch start time $s^{\mathrm{F}}_v$ from the completion times of its predecessors and the availability of the fetch stage. For each predecessor $u$, the model then computes the input arrival time $a_{uv}=f_u+c_{uv}$, where $f_u$ is the predecessor's finish time and $c_{uv}$ combines the cost of accessing its assigned storage tier, proportional to data size, and the communication cost of the link from $m_u$ to $m$. When processing the last successor that reads a predecessor's data from a given tier, the corresponding tier space is released. For entry tasks, maxima over $\pred(v)$ are taken as zero.

The \emph{execute stage} begins at $s^{\mathrm{X}}_v$, when all inputs have arrived and the execute stage of $m$ is available, and lasts $w_v$. The \emph{store stage} first determines the task's finish time $f_v$ from the completion of execution and the availability of the store stage. It then records the outputs of $v$ in their assigned tiers, adding an overflow penalty $\beta$ to $f_v$ for each write that exceeds the corresponding tier capacity. After evaluating the task, the model updates the three stage availability times and the machine timer $\theta_m$ to reflect the resulting state. Once all placements have been evaluated, the workload makespan is the largest machine timer, $C_{\max}=\max_m\theta_m=\max_v f_v$.

To assess its fidelity, the Python evaluation model was compared against a more detailed hardware model implemented in SystemC~\citep{ieee1666} using transaction-level modeling (TLM)~\citep{cai2003tlm}. The two models produced similar results, supporting the use of the Python model as a computationally efficient alternative for scheduler training.

\FloatBarrier

\section{Sensitivity Analysis}
\label{app:sensitivity}

Table~\ref{tab:main} varies the workload, from graphs of about 90 tasks to more than 16{,}000 and across a wide range of CCR (Table~\ref{tab:workloads}), but keeps the platform fixed at 32 machines with the same tier capacities. This section varies the platform instead. Two of its properties shape how hard the scheduling decisions are: the capacity of the low-cost tiers (such as \textsc{LOCAL}), which sets how many cheap options each transfer has, and the number of machines, which sets how much data must leave its machine and cross between groups. The comparison throughout is with CA-HEFT, among the strongest baselines in Table~\ref{tab:main} and one that already accounts for contention.

In this experiment, tier capacity is varied on \textsc{MatInv}, the graph with the most contention, by scaling the capacities $\kappa$ of the \textsc{local}, \textsc{m2m}, and \textsc{group} tiers by $\{0.5, 1, 2, 4\}$; the \textsc{global} tier remains unlimited. Here SCHEMA is the policy trained at the default capacity, evaluated without retraining. The capacities enter its observation through the tier estimate, which reflects how full each tier is relative to its capacity, so it sees each change, although apart from the default it has never been trained on any of them.

Moreover, machine count is varied on SPEC (fpppp), a standard benchmark derived from a real application, with $M \in \{8, 16, 32\}$, which takes the platform from one group to four. At every setting, the tasks of fpppp far outnumber the machines, which is the case SCHEMA is designed for. Changing the number of machines changes the platform itself, including its groups and links, and the input of the machine-selection policy, which covers every machine. A policy trained on 32 machines therefore cannot be applied directly to 8 or 16, so SCHEMA is retrained for each $M$ with the hyperparameters of the main experiments. Each row of eight machines forms a group, with the link pattern and per-link cost of Appendix~\ref{app:platform}; at $M=8$ the machines form a single group joined by one ring. CA-HEFT is also rerun at every setting, all schedules are replayed through the evaluation function of Appendix~\ref{app:sim}, SCHEMA uses greedy decoding, and its makespans are reported as mean $\pm$ standard deviation over five training seeds. Table~\ref{tab:sensitivity} reports the results for both studies; the rows marked $\dagger$ use the configuration of Table~\ref{tab:main} and match its results.

\begin{table}[ht]
\centering
\caption{Sensitivity to tier capacity and machine count. \textsc{SCHEMA}: mean $\pm$ std over 5 seeds. $\Delta$: makespan reduction relative to CA-HEFT. $\dagger$: default configuration (Table~\ref{tab:main}).}
\label{tab:sensitivity}
\small
\begin{tabular}{ll rrr}
\toprule
Factor & Value & CA-HEFT & \textsc{SCHEMA} & $\Delta$ (\%) \\
\midrule
\multirow{4}{*}{\shortstack[l]{Tier capacity scale\\ \textsc{MatInv}, no retraining}}
 & $\times 0.5$         & 34,483 & 32,306.0 $\pm$ 2,744.4  & 6.3  \\
 & $\times 1^{\dagger}$ & 30,784 & 22,050.2 $\pm$ 1,772.6 & 28.4 \\
 & $\times 2$           & 30,891 & 21,854.6 $\pm$ 2,019.4  & 29.3 \\
 & $\times 4$           & 30,743 & 20,959.0 $\pm$ 2,028.5 & 31.8 \\
\midrule
\multirow{3}{*}{\shortstack[l]{Machines $M$\\ SPEC (fpppp), retrained}}
 & 8 \;($N/M \approx 42$)              & 1,385 & 1,355.4 $\pm$ 50.9 &  2.1 \\
 & 16 \;($N/M \approx 21$)             & 1,459 & 1,428.0 $\pm$ 25.3 & 2.1 \\
 & 32$^{\dagger}$ \;($N/M \approx 10$) & 1,589 & 1,435.0 $\pm$ 55.7 & 9.7 \\
\bottomrule
\end{tabular}
\end{table}

\paragraph{SCHEMA leads at every setting.} Across all seven platform configurations in Table~\ref{tab:sensitivity}, SCHEMA produces shorter schedules than CA-HEFT. Both studies show the same pattern: the margin is largest where the platform gives the scheduler the most to decide.

\paragraph{More capacity, more to exploit.} Additional tier capacity gives the scheduler more low-cost options for each transfer, which pays off only for a scheduler that uses them. CA-HEFT's makespan barely moves (30{,}784 to 30{,}743, $-0.1\%$): its task priorities are fixed in advance by upward rank and do not respond to tier occupancy. SCHEMA, whose tier estimate reflects the available capacity, turns the same additional room into a 4.9\% shorter schedule without retraining, and its margin grows from 28.4\% at $\times 1$ to 29.3\% at $\times 2$ and 31.8\% at $\times 4$, each more than four standard deviations across seeds. At $\times 0.5$, a capacity tighter than any the policy was trained on, SCHEMA still finishes ahead of CA-HEFT (32{,}306 versus 34{,}483), although its lead narrows to 6.3\%, within seed variation. This is the cost of using a policy on a platform tighter than the one it was trained on. Retraining at that capacity, as is done for the machine-count study, is the natural way to address it.

\paragraph{More machines, more communication to manage.} With more machines, each holds fewer tasks, so more data moves between machines instead of staying local, and more of it crosses groups over the shared group and global buses. Both methods slow down as a result, which indicates that a workload of this size is communication-bound on this platform. SCHEMA absorbs this far better: from 8 to 32 machines, CA-HEFT's makespan rises by 14.7\% and SCHEMA's by only 5.9\%. As a result, SCHEMA's margin widens from 2.1\% to 9.7\%, a gap nearly three times the variation across seeds. At 8 machines,  all machines belong to a single group and much of the data stays on the machine that produced it. With so few meaningful placement choices, a good heuristic already comes close, and SCHEMA's lead at 8 and 16 machines is within seed variation. Having many tasks per machine means communication decisions come up often; having several groups and many tier options means those decisions matter. SCHEMA gains the most when both hold.

SCHEMA outperforms a contention-aware heuristic on every platform tested, and its lead grows exactly where scheduling becomes hardest: when more low-cost capacity is available to exploit, and when more data must travel across machines and groups. Table~\ref{tab:main} shows the same pattern on the workload side, where the lead is largest on the graphs with the highest CCR. Whether the difficulty comes from the platform or from the workload, the more communication there is to manage, the more SCHEMA gains, which is the behavior its contention-aware design is built to deliver.

\section{Training and Scheduling Cost}
\label{app:cost}

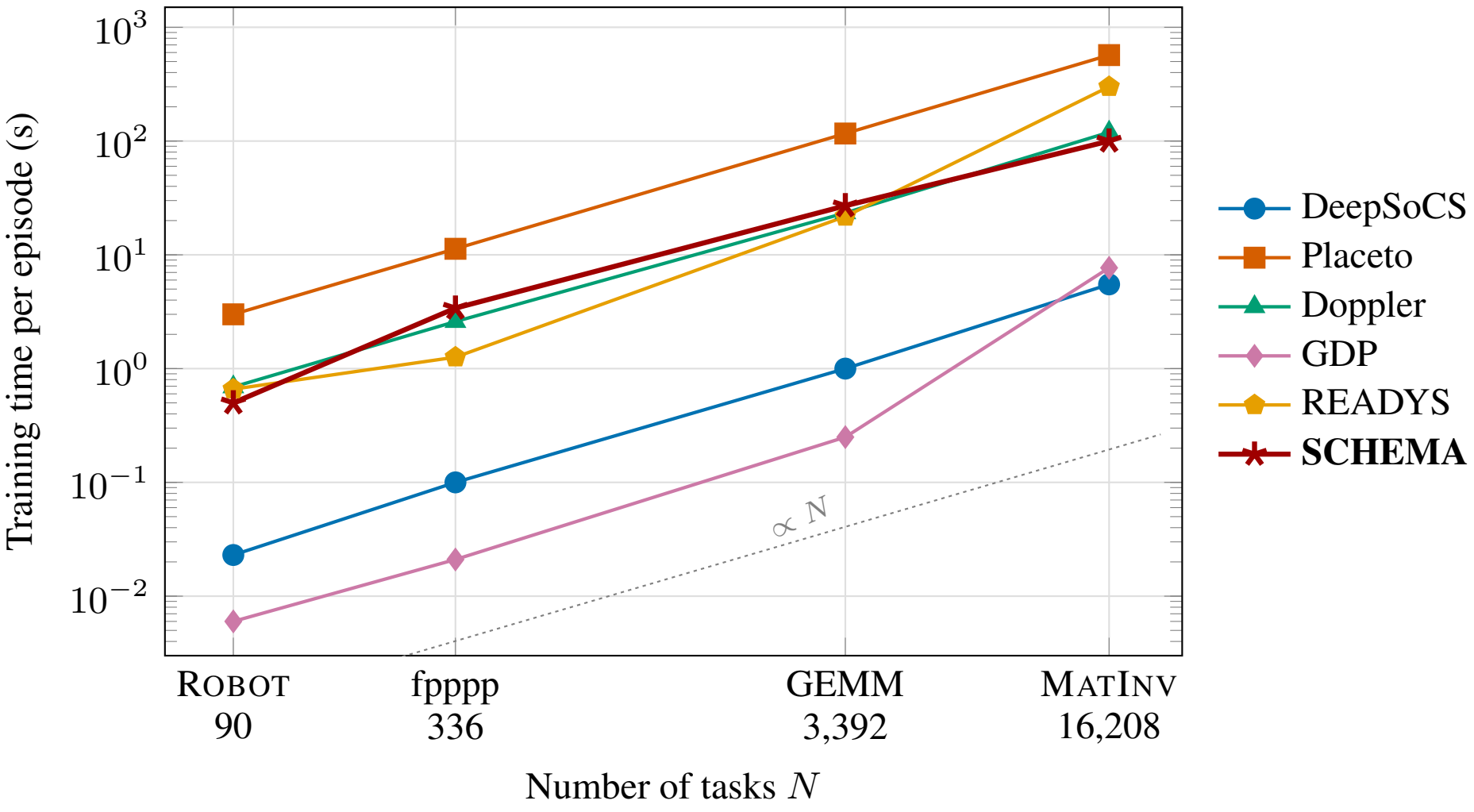
\begin{figure}[ht]
\centering
\begin{tikzpicture}
\definecolor{cDS}{HTML}{0072B2}
\definecolor{cPL}{HTML}{D55E00}
\definecolor{cDP}{HTML}{009E73}
\definecolor{cGD}{HTML}{CC79A7}
\definecolor{cRE}{HTML}{E69F00}
\definecolor{cSM}{RGB}{159,0,0}
\begin{loglogaxis}[
    width=0.72\textwidth, height=0.5\textwidth,
    xlabel={Number of tasks $N$},
    ylabel={Training time per episode (s)},
    xmin=60, xmax=25000, ymin=0.003, ymax=1500,
    xtick={90,336,3392,16208},
    xticklabels={\textsc{Robot}\\90, fpppp\\336, GEMM\\3{,}392, \textsc{MatInv}\\16{,}208},
    xticklabel style={align=center, font=\footnotesize},
    yticklabel style={font=\footnotesize},
    label style={font=\small},
    grid=major, major grid style={gray!25},
    legend style={font=\footnotesize, draw=none, fill=none,
                  at={(1.02,0.5)}, anchor=west, cells={anchor=west}},
    every axis plot/.append style={thick, mark size=2.2pt},
]
\addplot[cDS, mark=*] coordinates
  {(90,0.023) (336,0.100) (3392,1.0) (16208,5.5)};
\addlegendentry{DeepSoCS}
\addplot[cPL, mark=square*] coordinates
  {(90,3.0) (336,11.3) (3392,116.5) (16208,569.6)};
\addlegendentry{Placeto}
\addplot[cDP, mark=triangle*] coordinates
  {(90,0.69) (336,2.59) (3392,23.37) (16208,119.53)};
\addlegendentry{Doppler}
\addplot[cGD, mark=diamond*] coordinates
  {(90,0.006) (336,0.021) (3392,0.25) (16208,7.69)};
\addlegendentry{GDP}
\addplot[cRE, mark=pentagon*] coordinates
  {(90,0.66) (336,1.26) (3392,21.74) (16208,300.32)};
\addlegendentry{READYS}
\addplot[cSM, mark=star, very thick, mark size=3pt] coordinates
  {(90,0.5) (336,3.4) (3392,27) (16208,100)};
\addlegendentry{\textbf{SCHEMA}}
\addplot[gray, densely dotted, thin, domain=70:22000, samples=2, forget plot] {1.2e-5*x};
\node[gray, font=\scriptsize, rotate=24] at (axis cs:2600,0.05) {$\propto N$};
\end{loglogaxis}
\end{tikzpicture}
\caption{Training time per episode of the learned methods on 32 machines (log--log scale), excluding one-time overheads such as graph loading and final evaluation. The dotted line marks linear growth in the number of tasks.}
\label{fig:train_time}
\end{figure}

This section reports the computational cost of SCHEMA and the baselines. Learned schedulers and classical heuristics incur their costs at different points: a learned scheduler is trained once per workload, offline, after which each schedule takes a single pass of its policy, while a heuristic needs no training but repeats its full computation for every schedule. Table~\ref{tab:sched_time} therefore reports the time each classical heuristic and SCHEMA takes to produce a schedule, and Figure~\ref{fig:train_time} the training time per episode of the learned methods. All timings were measured on a single NVIDIA GeForce RTX 4080 SUPER.

\paragraph{Scheduling time.} Once trained, SCHEMA produces a schedule in a single greedy pass of its policy, with no search or repeated sampling, taking from about 0.05 seconds on \textsc{Robot} to about 60 seconds on \textsc{MatInv} (Table~\ref{tab:sched_time}). On the largest workload this lies within the range of the classical heuristics, between CA-HEFT (15\,s) and IPEFT (107\,s), while the resulting schedule is 28.4\% shorter than CA-HEFT's (Table~\ref{tab:sensitivity}). On the smaller workloads the heuristics are mostly faster, but every method produces a schedule within seconds, well within the time available for offline scheduling.

\begin{table}[ht]
\centering
\caption{Time to produce one schedule on 32 machines, in seconds. \textsc{SCHEMA} uses a single greedy pass of its trained policy.}
\label{tab:sched_time}
\small
\begin{tabular}{lrrrr}
\toprule
Method & \textsc{Robot} & SPEC fpppp & GEMM & \textsc{MatInv} \\
\midrule
HEFT    & 0.006 & 0.03 & 0.54 & 10.0 \\
PEFT    & 0.014 & 0.11 & 0.94 & 16.8 \\
IPEFT   & 0.07  & 0.52 & 5.4  & 107  \\
CA-HEFT & 0.02  & 0.19 & 1.3  & 15.1 \\
\midrule
\textsc{SCHEMA} (inference) & 0.05 & 1.45 & 6.5 & 60 \\
\bottomrule
\end{tabular}
\end{table}

\paragraph{Training time.} For each learned method, an episode consists of scheduling the entire workload and then updating the policy, as defined in the method's original paper.\footnote{GDP processes up to 32 episodes in parallel, with time averaged per episode within each batch. Doppler Stage~I additionally evaluates each generated schedule once per episode to track the best placement.} Time per episode is estimated from two runs on the same workload with different numbers of episodes: the difference in wall-clock time divided by the difference in episode counts gives the cost of one additional episode, removing one-time overheads such as graph loading and final evaluation, following the benchmarking practice discussed by~\citet{kaddour2023notrainnogain}. SCHEMA trains at a cost comparable to the other learned methods, and on the largest workload it is among the cheapest: on \textsc{MatInv}, an episode takes about 100\,s, less than Doppler, READYS, and Placeto (Figure~\ref{fig:train_time}). It also scales well, with training time growing more slowly than the number of tasks between GEMM and \textsc{MatInv}, while READYS and GDP grow much faster. DeepSoCS and GDP train faster per episode, but neither models contention. Much of SCHEMA's training time goes into its tier-estimation features, which at each step estimate the transfer cost of every ready task on every machine. This is the computation that makes contention visible to the policy, and the source of its advantage in schedule quality.

\end{document}